\documentclass[journal]{IEEEtran}

\usepackage[T1]{fontenc}
\usepackage[utf8]{inputenc}
\usepackage{booktabs}
\usepackage{tabularx}
\usepackage{array}
\usepackage{graphicx}
\usepackage{amsmath}
\usepackage{amssymb}
\usepackage{cite}
\usepackage{xurl}
\usepackage{multirow}
\usepackage{float}
\usepackage{placeins}
\usepackage{xcolor}
\usepackage{tcolorbox}

\definecolor{SBBoxNavy}{HTML}{123448}
\definecolor{SBBoxBackground}{HTML}{F3F7F8}
\definecolor{SBBoxBorder}{HTML}{82949F}

\newtcolorbox[auto counter]{sbmonitoringbox}[2][]{
    colback=SBBoxBackground,
    colframe=SBBoxBorder,
    colbacktitle=SBBoxNavy,
    coltitle=white,
    fonttitle=\bfseries\footnotesize,
    fontupper=\footnotesize,
    title={Box~\thetcbcounter: #2},
    boxrule=0.4pt,
    arc=1pt,
    left=7pt,
    right=7pt,
    top=6pt,
    bottom=6pt,
    toptitle=3pt,
    bottomtitle=3pt,
    before skip=0pt,
    after skip=0pt,
    #1
}

\begin{document}

\title{Wireless Sensing for Sleep Bruxism Monitoring: What Radar Measures and What Needs Validation}

\author{
Yueyue Guo,
Yuanhao Cui,~\IEEEmembership{Senior Member,~IEEE},
Qiankai Shen,
Xiaojun Jing,
Jie Yang,
and Zhiyong Feng,~\IEEEmembership{Fellow,~IEEE}%
\thanks{This work was supported by the National Natural Science Foundation of China under
Grant 62601077, in part by the Fundamental and Interdisciplinary Disciplines Breakthrough
Plan of the Ministry of Education of China under Grant JYB2025XDXM119, and in part by the
Fundamental Research Funds for the Central Universities. (\textit{Corresponding author:
Yuanhao Cui.})

Yueyue Guo, Yuanhao Cui, Qiankai Shen, Xiaojun Jing, and Zhiyong Feng are with the
School of Information and Communication Engineering, Beijing University of Posts and
Telecommunications, Beijing 100876, China (e-mail: yueyueguo@bupt.edu.cn;
yuanhao.cui@bupt.edu.cn; sqk140058@bupt.edu.cn; jxiaojun@bupt.edu.cn;
fengzy@bupt.edu.cn).

Jie Yang is with the National Mobile Communications Research Laboratory and the
Frontiers Science Center for Mobile Information Communication and Security, Southeast
University, Nanjing 210096, China (e-mail: yangjie@seu.edu.cn).}
}

\markboth{IEEE SENSORS MAGAZINE}{IEEE SENSORS MAGAZINE}

\maketitle

\begin{abstract}
Sleep bruxism involves jaw-muscle activity during sleep.
Grinding moves the jaw and deforms the overlying skin,
whereas sustained clenching may involve limited jaw
displacement. Facial electrodes can make repeated
overnight assessments burdensome. Radar and Wi-Fi can
remotely detect changes in radio-frequency signals
reflected by moving tissue, including contributions from
chest motion (respiration and cardiac motion), throat
motion (swallowing), and other body movements. We therefore
examine how to distinguish jaw motion from these competing
sources and group detections from successive analysis
windows into a single candidate jaw-motion event.
The tutorial relates current assessment methods to
physical changes accessible to wireless sensing.
Numerical examples then explain how motion direction,
overlapping reflections, and signal processing shape
measurements. In 40 awake adults, we tested whether
selected 2-s radar spectrograms could distinguish
instructed grinding, other movements, and stillness
in participants held out from training. Temporal sequence
models achieved mean Macro-F1 scores of 88.32\%--89.26\%,
outperforming the model that averaged features over the
whole window (78.09\%). An evidence ladder and validation
protocol chart a path from controlled recognition to
continuous overnight and multi-night monitoring.
Although respiratory and cardiac motion can complicate
jaw-motion attribution, we propose testing whether
including them alongside jaw-motion measurements improves
agreement with independently scored sleep events.
Reliable nightly monitoring requires well-defined
candidate-event boundaries, validation against an
independent sleep reference, and explicit accounting
of usable sleep observation time.
\end{abstract}


\section{Introduction}

The clinical definition of sleep bruxism (SB) centers on
masticatory muscle activity during sleep. This activity can occur
in rhythmic bursts (phasic) or as sustained contractions (tonic)
\cite{verhoeff2025definitions}. Estimates depend on how SB is
assessed. In a study of 1,042 adults \cite{maluly2013prevalence},
12.5\% reported SB, 7.4\% met the study's polysomnography
(PSG) criteria, and 5.5\% met both. The self-report estimate
was close to the 13\% reported in a systematic review
\cite{manfredini2013epidemiology}. SB is a motor behavior that
can be a risk factor for tooth wear, damage to teeth and dental
restorations, and masticatory muscle pain
\cite{lobbezoo2018consensus,manfredini2024stab}.

\begin{figure*}[!t]
    \centering
    \includegraphics[width=0.85\textwidth]{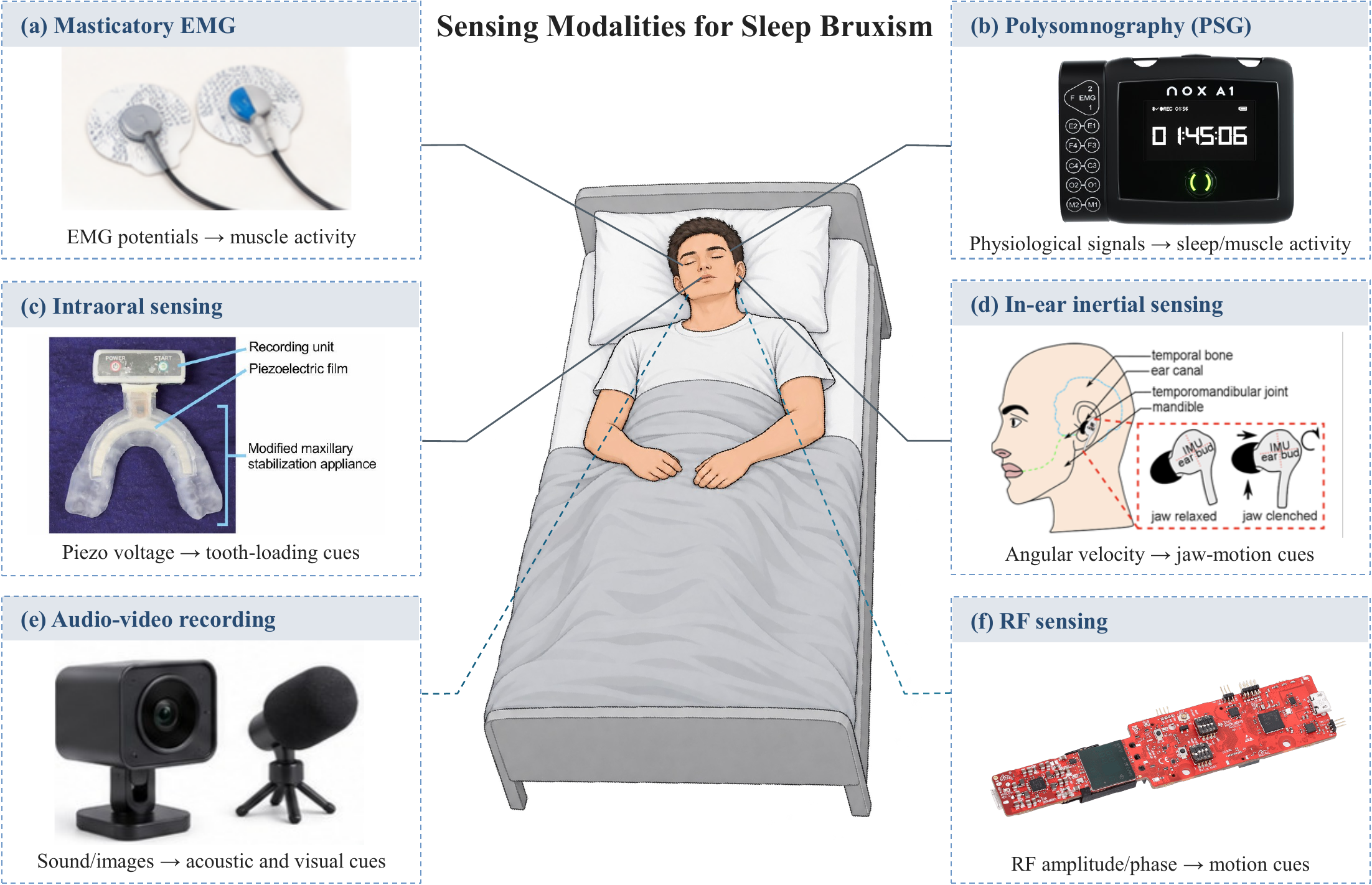}
    \caption{Sensing modalities for sleep bruxism assessment,
illustrating sensor placement and observable information.
Solid and dashed lines indicate contact and contactless
sensing, respectively.
Panel (b) shows a Nox polysomnography recorder
\cite{noxA1sDevice}, (c) a piezoelectric splint
\cite{aoki2022intrasplint}, (d) in-ear inertial sensing
of jaw motion \cite{rupavatharam2019inear}, and (f) a
Texas Instruments IWR6843AOPEVM radar board
\cite{tiIWR6843AOPEVM}.
The equipment in (a) and (e) is illustrative.}
    \label{fig:bruxism_modalities}
\end{figure*}

SB activity can vary considerably from night to night.
In a five-night study, 4 of 10 participants with both self-reported
SB and clinical signs recorded two or fewer episodes per hour on
at least one night, falling below the study's criterion for SB
\cite{ohlmann2022variability}. With home PSG over three
consecutive nights, only 2 of 16 participants met the study's SB
criterion on the first night, compared with 6 and 7 on the second
and third nights, respectively
\cite{miettinen2018firstnight}. A single recording can therefore
give an incomplete picture of a person's activity.
Repeated recordings could show how often episodes occur,
how long they last, and how their timing varies within and
across nights. The reference assessment combines PSG with
masseter electromyography (EMG) and synchronized audio and video.
Facial electrodes and trained scoring staff make repeated
full-night assessments demanding
\cite{lavigne1996psg,miettinen2020scoring}. Home alternatives
include skin electrodes for EMG, a splint worn over the teeth,
and an inertial sensor worn on the chin or in the ear
(Fig.~\ref{fig:bruxism_modalities})
\cite{thymi2021ambulatory,robin2022smartsplint,schlaepfer2026imu}.
These alternatives still require sensors or appliances to be
worn during sleep.

Wireless sensing removes the need for body attachment. For a radar
with its transmitter and receiver at the same location, the phase
of a reflected radio-frequency (RF) signal changes by approximately
$4\pi/\lambda$ per unit of radial displacement, where $\lambda$
is the wavelength \cite{chen2006microdoppler}. At 60~GHz, a
0.1-mm skin displacement toward the radar changes the phase of
an isolated reflection by about 0.25~rad (wavelength
approximately 5~mm). Microwave techniques have exploited this
sensitivity to record respiratory and cardiac motion since the
1970s \cite{lin1975respiration,lin1979apexcardiography}. The IEEE
802.11bf amendment, published in 2025, standardizes support
for wireless local area network (WLAN) sensing in license-exempt
bands from 1 to 7.125~GHz and above 45~GHz
\cite{ieee2025wlanSensing}. A consumer bedside display, the
second-generation Google Nest Hub, already uses Soli radar for
sleep tracking \cite{dixon2021nestSleep}. The framework for
sixth-generation (6G) mobile systems also identifies integrated
sensing and communication (ISAC) as a usage scenario
\cite{itur2023imt2030}. These developments support the feasibility
of bedside RF recording. To identify SB-related motion, a receiver
must distinguish grinding from swallowing or head movement despite
their overlapping signals. Sustained clenching poses a different
problem because it may generate little movement.

The central message of this tutorial follows from these observations.
Jaw-muscle activity can move the jaw or deform the skin, producing
appreciable phase changes even for submillimeter radial motion.
A receiver picks up the resulting changes together with other
reflections. The hard part is to attribute motion to the jaw,
group detections into candidate events that can be compared with
reference SB scoring, and count and time those events reliably
over usable overnight recordings.

The article is written for researchers and engineers in wireless
sensing who are new to SB, and for dental and sleep clinicians
interested in contactless measurement. Fig.~\ref{fig:rf_information_flow}
follows a possible grinding movement from a bedside echo to a
nightly count. Sections II and III ask what each sensor can observe.
Sections IV and V explain how an echo becomes a candidate event
and which step the awake study tests. Section VI asks what evidence
would justify interpreting those events during sleep. In our
earlier work, we analyzed how grinding perturbs radar phase using
data from three volunteers \cite{shen2026bruxism} and explored
the classification of bruxism behaviors using radar spectrograms
in a 20-participant study \cite{guo2026teethgrinding}. Here we
expand the latter study to 40 participants and evaluate recognition
in people held out from training. We use this example to show
what controlled motion recognition establishes and how overnight
monitoring would need to be validated.

\section{What Can Sensors Measure in Sleep Bruxism?}

Masticatory muscle activity during SB can produce measurable
changes in tooth loading, jaw position, and facial deformation,
and may also generate sound. Different sensing modalities
capture different aspects of this activity, as illustrated
in Fig.~\ref{fig:bruxism_modalities} and summarized in
Table~\ref{tab:sensing_evidence}. During grinding, the teeth slide
against one another as the jaw moves. During sustained clenching,
the teeth bear a load with relatively little jaw displacement.
The broader definition of bruxism also includes bracing (holding
the jaw steady) and thrusting (moving it forcefully), both of
which can occur without tooth contact
\cite{verhoeff2025definitions}. These behaviors therefore produce
different combinations of measurable signals. For example, during
sustained clenching, jaw-muscle EMG may show sustained activation,
while a bedside radar may capture most of the movement at the
onset and release of the clench.

\begin{table*}[!t]
\caption{Sensing Modalities for Sleep Bruxism: Measurements,
Limitations, and Representative Evidence}
\label{tab:sensing_evidence}
\centering
\footnotesize
\setlength{\tabcolsep}{3pt}
\renewcommand{\arraystretch}{1.06}
\begin{tabularx}{\textwidth}{@{}
>{\raggedright\arraybackslash}p{0.18\textwidth}
>{\raggedright\arraybackslash}p{0.17\textwidth}
>{\raggedright\arraybackslash}p{0.17\textwidth}
>{\raggedright\arraybackslash}p{0.15\textwidth}
>{\raggedright\arraybackslash}X@{}}
\toprule
\textbf{Modality and signal} &
\textbf{Observable information} &
\textbf{Key limitations} &
\textbf{Deployment} &
\textbf{Representative evidence} \\
\midrule

\textbf{PSG with jaw EMG and audio--video}\newline
Electrical potentials, sound, and images &
Sleep state, jaw-muscle activity, and behavior &
No direct measure of tooth-contact force &
Multiple electrodes and leads &
Reference for scoring jaw-muscle events during sleep~\cite{lavigne1996psg,miettinen2020scoring}. \\

\addlinespace[3pt]

\textbf{Portable EMG with optional ECG}\newline
Muscle and cardiac potentials &
Muscle activity timing and duration, with optional ECG cues~\cite{castroflorio2013signals} &
No direct tooth load or jaw trajectory data. Sleep staging requires other signals &
Home use requires consistent electrode placement~\cite{thymi2021ambulatory} &
Participant-level SB classification vs.\ PSG (5 studies, $n=163$, very low certainty)~\cite{cidverdejo2024instrumental}. \\

\addlinespace[3pt]

\textbf{Instrumented splint}\newline
Force, pressure, or deformation &
Timing and duration of tooth loading, plus local force if calibrated &
Misses muscle activity without splint loading. No sleep staging &
Fitted splint worn for 10 consecutive nights at home~\cite{robin2022smartsplint} &
Detection of EMG-scored SB events during portable PSG ($n=6$). Median sensitivity 86.1\% and median positive predictive value 58.5\%~\cite{aoki2022intrasplint}. \\

\addlinespace[3pt]

\textbf{Inertial sensing}\newline
Acceleration and angular velocity &
Jaw-motion patterns and timing &
No direct measure of muscle activation or tooth loading &
Chin or ear sensor~\cite{schlaepfer2026imu,rupavatharam2019inear} &
Detection of rhythmic jaw-muscle activity in 10-s windows vs.\ PSG ($n=28$, suspected obstructive sleep apnea)~\cite{martinot2021mandibular}. \\

\addlinespace[3pt]

\textbf{Audio--video}\newline
Sound pressure and image intensity &
Grinding sounds and visible movements &
May miss silent activity. No direct EMG or tooth load data &
Requires clear audio and an unobstructed view &
Similar full-recording jaw-muscle activity indices for PSG with audio
and PSG with audio--video ($n=19$)~\cite{miettinen2020scoring}. \\

\addlinespace[3pt]

\textbf{Contactless RF}\newline
Changes in signal amplitude and phase &
Motion cues that may reflect jaw activity &
Uncertain motion source. No direct EMG or tooth load data &
Bedside sensor without body contact &
Recognition of instructed jaw gestures and grinding while awake~\cite{siddiqi2024mmjaw,shen2026bruxism,guo2026teethgrinding}.
No validation against PSG during sleep. \\

\bottomrule
\end{tabularx}

\vspace{3pt}
\begin{minipage}{\textwidth}
\footnotesize
\textit{Abbreviations.} PSG: polysomnography;
EMG: electromyography; ECG: electrocardiography;
RF: radio frequency; SB: sleep bruxism.
\quad\textit{Note.}~Performance estimates are not
directly comparable across tasks. Home use alone
does not establish accuracy across nights.
\end{minipage}
\end{table*}

Surface EMG electrodes placed over the masseter record its
electrical activity, including activation that produces little
visible jaw movement. However, swallowing, yawning, and other
orofacial behaviors can also produce activity in this signal.
Reference assessment therefore considers both muscle activity
and its physiological and behavioral context. In PSG,
electroencephalography (EEG) and electrooculography (EOG) help
scorers determine whether the person is asleep, while synchronized
audio and video provide cues such as grinding sounds and visible
head movement \cite{miettinen2020scoring}. Within the EMG record,
phasic episodes contain repeated bursts, tonic episodes contain
sustained activity, and mixed episodes contain both
\cite{miettinen2018firstnight}. The importance of complementary
measurements was demonstrated in a comparison involving 19
volunteers, in which EMG-only scoring produced 6--20 times as
many false-positive events as the PSG setups. For sleep-time
jaw-muscle activity, PSG with audio and PSG with audio and video
gave closely agreeing indices (intraclass correlation coefficient,
0.970). At the event level, PSG with audio detected 75.7\% of
reference sleep-time events (Table~4 in
\cite{miettinen2020scoring}). These findings illustrate that
measuring muscle activity and correctly identifying its associated
behavior are distinct tasks.

For repeated home monitoring, portable sensing systems retain
selected measurements while reducing the burden of full PSG
assessment. Portable EMG tracks jaw-muscle activity, and some
systems incorporate heart-rate changes derived from
electrocardiography (ECG) as additional cues for event detection
\cite{castroflorio2013signals}. These cues are relevant because
SB episodes have been associated with increased cardiac
sympathetic activity and sleep microarousals
\cite{huynh2006cardiac}. Across five studies involving 163
participants, portable EMG had a pooled sensitivity of 70.7\%
and specificity of 87.2\% for participant-level SB classification
against PSG. Wide confidence intervals, risk of bias, and
between-study differences made these estimates highly uncertain
\cite{cidverdejo2024instrumental}. Instrumented splints offer
a different measurement by responding to tooth loading rather
than muscle electrical activity. Repeated home recordings can
reveal the onset and duration of loading
\cite{robin2022smartsplint}, while estimating force magnitude
requires calibration. These approaches thus provide different
information about SB, even when both are used for home monitoring.

Jaw movement provides another observable manifestation of SB.
Inertial sensors worn on the chin or in the ear can capture
motion patterns associated with jaw activity. In patients
evaluated for suspected obstructive sleep apnea, Martinot et al.\
tested whether chin motion measured by an inertial sensor could
identify intervals scored as rhythmic masticatory muscle activity
(RMMA) on PSG \cite{martinot2021mandibular}. In an independent
validation group of 28 patients, classification of 10-s windows
achieved an RMMA sensitivity of 84.3\% and an overall three-class
epoch-by-epoch agreement of $\kappa=0.799$ with PSG scoring
\cite{martinot2021mandibular}. These results demonstrate that
jaw-motion measurements can provide information associated with
reference-scored muscle activity. Wireless sensing also provides
motion-related information but does not require a sensor attached
to the body. Unlike a chin-mounted inertial sensor, however, a
bedside radar receives reflections from multiple surfaces, making
the source of the observed motion harder to identify.

As summarized in Table~\ref{tab:sensing_evidence}, these sensing
modalities provide complementary rather than equivalent information
about SB. Contactless RF sensing observes motion without body
attachment but does not directly measure muscle activation or tooth
loading. Understanding how jaw-related motion alters radio signals
and how it can be distinguished from competing movements is therefore
fundamental to wireless SB monitoring.

\section{Wireless Sensing of Jaw Motion}

\subsection{How Motion Changes a Wireless Signal}

Consider a radar directed toward a sleeper's face. Part of the
transmitted wave reflects from the facial surface and returns to the
receiver. Jaw movement and facial skin deformation change this reflection's travel distance. The receiver measures combined echoes from the scene. To see how movement affects one echo, consider its amplitude (strength) and its phase. Phase describes
the position of the returning wave within its repeating cycle relative
to a reference wave. Changing the travel distance shifts this relative position, providing a way to follow small movements.

For a radar with its transmitter and receiver at the same location,
the wave travels to a moving surface and back, so a radial
displacement of $\Delta r$ changes the propagation distance by
$2\Delta r$. A one-wavelength path-length change corresponds to a phase shift of \(2\pi\), giving
\begin{equation}
    |\Delta\phi|
    \approx
    \frac{4\pi}{\lambda}|\Delta r|,
\end{equation}
where $\lambda$ is the wavelength. At 60~GHz, the wavelength is
approximately 5~mm, so a 0.1-mm radial movement changes the phase of
this reflection by about 0.25~rad. Small surface movements can thus
produce appreciable changes within a wave cycle
\cite{chen2006microdoppler}.

The direction of movement determines how much the travel distance
changes. Motion directly toward or away from the radar changes it most
strongly. If a small displacement of magnitude $d$ makes an angle
$\theta$ with this direction, its radial component is approximately
$d\cos\theta$. At $60^\circ$, the same displacement produces half the
path-related phase change. Turning the head changes the angle between
jaw movement and the radar's line of sight. As this angle approaches
$90^\circ$, the radial component approaches zero even if the jaw
moves by the same amount.

A bedside receiver also collects reflections from the chest, other
body regions, and surrounding objects. For one measurement channel,
the complex propagation response can be grouped as
\begin{equation}
    H(t)
    =
    H_{\mathrm{s}}
    +
    H_{\mathrm{jaw}}(t)
    +
    H_{\mathrm{other}}(t),
\end{equation}
where $H_{\mathrm{s}}$ represents approximately stationary
contributions, $H_{\mathrm{jaw}}(t)$ contains contributions affected
by jaw-related movement, and $H_{\mathrm{other}}(t)$ contains those
affected by other movements. Each complex term has an amplitude and phase, and the receiver observes their sum. This static-plus-moving-path view also applies
to Wi-Fi channel state information (CSI). On a Wi-Fi link with
separate transmit and receive antennas, a reflecting surface can
move closer to one antenna and farther from the other. Its phase
shift depends on the net change in the two path lengths. Both
technologies therefore record jaw-related changes within a mixture
of propagation paths \cite{wang2015carm}.

\subsection{Motion Sensitivity and Range Resolution}

Range resolution determines how closely spaced two reflecting
surfaces can be distinguished by distance. Phase changes provide a way
to follow motion within a selected return even when no positional
change is resolved in the distance profile. Thus, radar can respond to fine movements even when nearby reflections overlap.

A frequency-modulated continuous-wave (FMCW) radar separates returns
using their travel delays. It transmits repeated frequency sweeps (chirps) and compares each echo with the ongoing transmission. For a linear chirp and a nearly stationary surface,
a longer round-trip delay produces a larger frequency difference,
called the beat frequency. Surface motion can also shift this
frequency. Processing displays these returns in distance intervals
called range bins. The nominal range-resolution scale is
\begin{equation}
    \delta R
    \approx
    \frac{c}{2B_{\mathrm{obs}}},
\end{equation}
where $c$ is the speed of light and $B_{\mathrm{obs}}$ is the frequency
span observed during sampling. Increasing this bandwidth improves the
ability to separate nearby reflectors
\cite{dham2020chirpparameters}.

Our case-study settings provide a concrete example. The radar collects
256 samples at five million samples per second, covering
$51.2~\mu\mathrm{s}$ of each chirp. During that interval, the transmitted
frequency increases at approximately 30~MHz per microsecond.
Multiplying the chirp slope ($30~\mathrm{MHz}/\mu\mathrm{s}$) by the
sampling duration ($51.2~\mu\mathrm{s}$) gives a bandwidth of
1.536~GHz. Equation~(3) then gives a nominal range resolution
of 9.8~cm. The full $60~\mu\mathrm{s}$ ramp spans approximately
1.80~GHz, but only the sampled portion contributes to this
calculation.

Now consider two hypothetical reflecting surfaces at distances of
50 and 55~cm. Their 5-cm separation is below the nominal 9.8-cm range resolution. Therefore, they may appear as one broad peak in the range profile. Either
surface can still move within that region. A 0.1-mm radial
displacement changes the phase of its reflection by
approximately 0.25~rad, even though its position remains within the
same range bin. The distance profile may therefore show no clearly
resolved positional change while the return phase varies.

The selected range bin consequently defines an observation region
that may contain several reflecting surfaces. The receiver adds
the echoes from both surfaces. The phase of their sum depends
on their relative strengths and phases, so the calculated
0.25-rad shift in one echo may appear quite different in the
recorded signal. Range processing narrows the observation region, but interpreting its changes still depends on the movements that contribute to the return.

\subsection{Motion Scales and Competing Sources}

The sensitivity that reveals jaw movement also admits other
physiological motion. In a 94-GHz radar experiment, Kim and Jeong
reported chest-displacement excursions of approximately 6.1~mm from
respiration and 0.26~mm from heartbeat \cite{kim2020wband}. For a single reflecting surface moving along the line of sight of a 60-GHz radar, Eq.~(1) converts these displacements to unwrapped phase changes of about 15.3 rad and 0.65 rad, respectively. Even the cardiac example exceeds the 0.25-rad change associated with a 0.1-mm radial movement.

When chest, throat, or other moving surfaces contribute to the
selected measurement, their returns combine with the jaw-related
contribution. A small movement near the jaw may therefore be recorded alongside larger respiratory motion or brief swallowing. Their influence depends on reflection strength and geometry, not just displacement. The phase of the combined return reflects this superposition rather than the trajectory of one anatomical structure. A large fluctuation in a bin near the face could reflect a swallow or a head turn. Its location, time course, and recurrence can help distinguish these possibilities.

\subsection{How Grinding and Clenching Modulate Radar Echoes}

Grinding combines tooth-contact sliding with muscle-driven
facial deformation. Our earlier radar analysis used both contributions to interpret recorded phase variations \cite{shen2026bruxism}. One proposed explanation is that, as the teeth slide under load, brief periods of sticking and slipping
introduce rapid fluctuations in jaw motion. The representative grinding spectra in that study showed increased energy above 5 Hz, including the 5–10 Hz band of the adjacent-sample phase-difference signal. This band describes fluctuations within an instructed grinding movement, not the repetition rate of distinct EMG bursts.

Muscle contraction supplies a second contribution by changing the
facial surface. Ultrasound measurements in 40 healthy adults found
mean increases in masseter thickness from rest to maximal clenching
of 4.3~mm in women and 5.4~mm in men \cite{kiliaridis1991masseterthickness}. These measurements describe muscle thickening but do not specify how far the overlying skin moves toward or away from a bedside radar. In the proposed interpretation, contraction and relaxation contribute to slower phase variations, while sliding contact may contribute to faster fluctuations \cite{shen2026bruxism}.

Together, these processes suggest several temporal cues for grinding: jaw displacement, irregular variations in contact sliding, and contraction-related facial deformation. A sustained clench has a different organization. Contraction changes the surface at onset and relaxation changes it again at offset. The intervening held state supplies less continuing displacement. A radar may therefore capture the onset and release of a clench even when a sustained contraction produces little motion between them. Synchronized jaw EMG could test whether muscle activity persists during that quiet interval.

\section{From Echoes to Nightly Activity Summaries}

\begin{figure*}[!tp]
    \centering
    \includegraphics[width=0.85\textwidth]{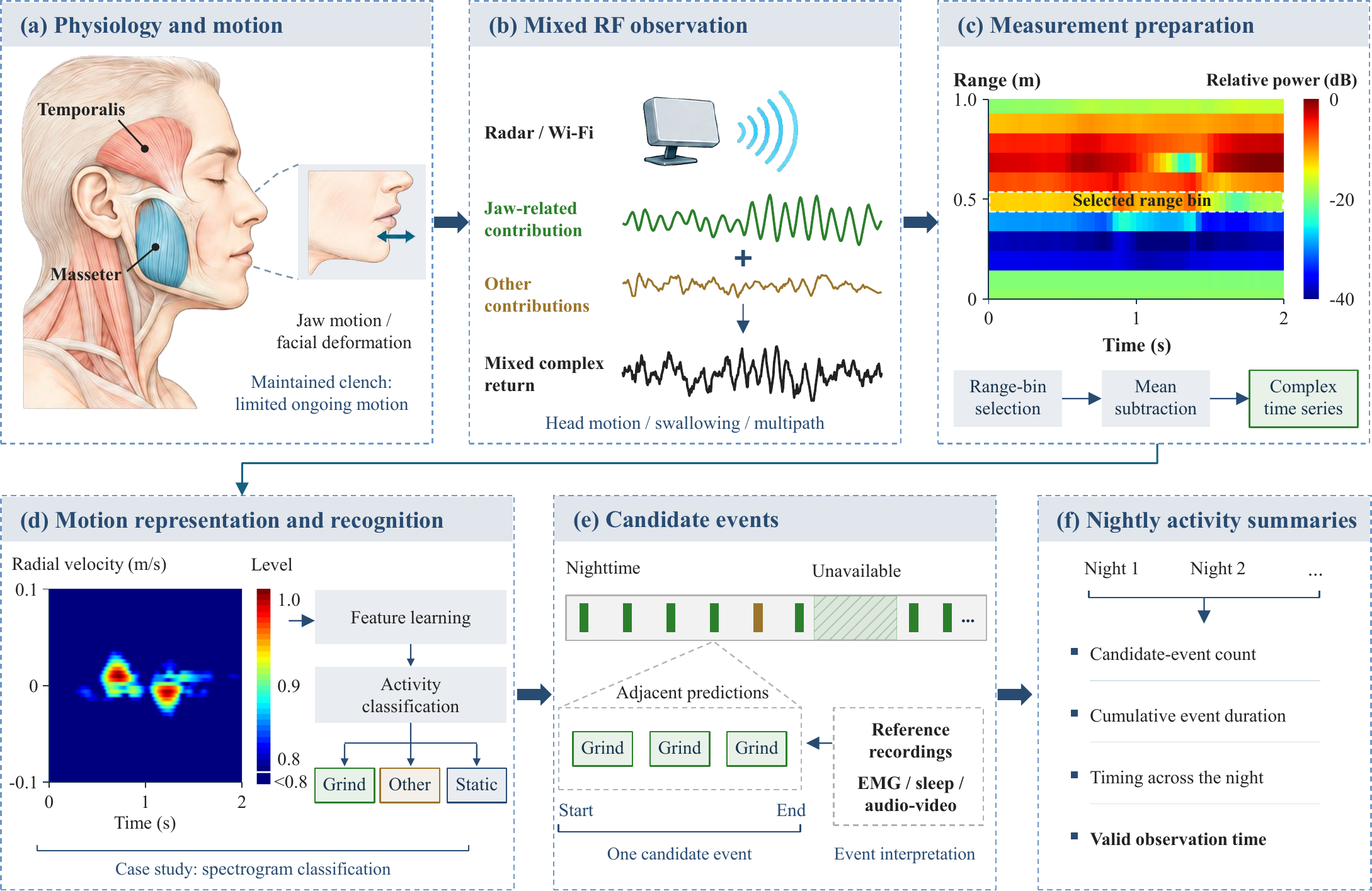}
    \caption{Information flow from orofacial motion to RF-based
    activity monitoring. Panels (c) and (d) show a measured range--time
    profile and a Doppler spectrogram, respectively. The case study
    evaluates classification of the preselected 2-s segments in (d).
    Panels (e) and (f) illustrate how such predictions could be used
    in overnight monitoring. Panels (a) and (b) are schematic.}
    \label{fig:rf_information_flow}
\end{figure*}

\subsection{Measurement Preparation}

Even after a jaw movement perturbs the echo, the receiver still
sees reflections from several surfaces. The first processing step
is to select a region near the face and track its combined return.
In FMCW radar, a range fast Fourier transform (FFT) converts the
samples within each chirp into a range profile. Applying this
transform to successive chirps produces a series of range profiles,
as illustrated in Fig.~\ref{fig:rf_information_flow}(c).
These two sampling dimensions are called fast time and slow time:
fast time uses within-chirp samples to estimate reflector distance,
while slow time tracks changes across chirps. Extracting the
complex value of the same range bin from each profile yields a
time series for the selected observation region. Wi-Fi systems
select or combine CSI measurements across subcarriers and antenna
links to obtain sequences for temporal analysis
\cite{wang2015carm}.

Range-bin selection determines which part of the scene contributes
to the subsequent motion analysis. The strongest return near the
expected head distance may originate from a larger reflecting
surface rather than the face. To favor facial reflections, our
approach identifies the bin with the highest mean magnitude in
this region and selects the preceding bin, closer to the radar.
The selected bin can still contain reflections from several
surfaces.

The selected complex return contains approximately stationary
and time-varying contributions. Subtracting its complex mean
reduces approximately stationary contributions. The remaining
variations include jaw-related movement and other activity
contributing to the same region. The resulting complex sequence
retains amplitude and phase information about these variations
for constructing motion representations.

\subsection{Motion Representation}

The selected complex return supports several representations.
Retaining it preserves amplitude and phase for Doppler analysis.
Alternatively, the complex samples yield a phase-angle time
series that wraps every $2\pi$. Phase unwrapping corrects these
apparent jumps by adding or subtracting multiples of $2\pi$.
Tracking the phase in this way requires sufficiently small
changes between successive samples. Subtracting successive phase
values then emphasizes rapid variations relative to slow ones.
This phase-difference representation was used in our earlier
grinding study to describe short-term fluctuations associated
with the movement \cite{shen2026bruxism}.

Our spectrogram pipeline applies a short-time Fourier transform
(STFT) to the selected complex return after mean subtraction.
The STFT yields a complex spectrum per overlapping window,
while the spectrogram shows how spectral strength evolves over
time \cite{allen1977stft}. Within each window, we subtract the
complex mean and apply a window function to reduce spectral
leakage before computing the FFT. For a coherent radar reflection,
motion toward or away from the sensor produces a Doppler shift,
whose magnitude is related to radial velocity by
\begin{equation}
    |v_r| = \frac{\lambda}{2}|f_D|,
\end{equation}
where $f_D$ is the Doppler frequency and $v_r$ is radial velocity.
For a single reflecting surface, positive and negative Doppler
shifts distinguish the two directions of radial motion under
the receiver's sign convention \cite{chen2006microdoppler}.
At 60~GHz, 40~Hz corresponds to approximately 0.1~m/s, allowing
the complex-return spectrogram to use a radial-velocity axis,
as in Fig.~\ref{fig:rf_information_flow}(d). A spectral peak
in the unwrapped phase trace tells us how often that phase
oscillates. Converting a frequency to speed with Eq.~(4)
requires a Doppler shift measured from the complex echo.

Window duration balances the ability to follow rapid changes
against the ability to distinguish nearby frequencies. A shorter
hop samples temporal evolution more densely without shortening
the observation duration of each spectrum. Zero-padding provides
a finer frequency grid, but resolving two nearby components
still depends on the observation duration and the window shape.

The resulting map describes when motion occurs, how long its
patterns persist, and how their frequency content develops.
With separate normalization of each crop, colors indicate
relative spectral magnitude within a crop and cannot be compared
directly across crops.

\subsection{Activity Recognition and Candidate Events}

Activity recognition associates patterns in the representation
with labeled behaviors. Some pipelines use hand-designed
descriptors, such as repetition and frequency distribution.
Others learn features from the signal or its representation.
Our phase-feature and spectrogram studies illustrate these
approaches \cite{shen2026bruxism,guo2026teethgrinding}.
mmJaw combined target-range selection and phase denoising
with detection and classification of instructed tapping,
clenching, and sliding \cite{siddiqi2024mmjaw}.

Recognizing activity within a selected window, as evaluated
in Section V, is only one step toward continuous monitoring.
An overnight system must also determine when possible
jaw-related movements occur and how long they last. It could
detect motion intervals before classifying them or classify
successive windows throughout the recording. An interval flagged
for possible jaw-related activity and assigned a predicted
behavior forms a candidate motion event.

Successive windows can yield multiple predictions for one
movement. Grouping nearby detections with the same predicted
target label helps avoid double counting, as
Fig.~\ref{fig:rf_information_flow}(e) illustrates with
consecutive \emph{Grind} predictions. For continuous monitoring,
report how merged event boundaries are set, the maximum gap
allowed between detections, and whether merging can cross
unusable intervals. The gap limit determines whether a brief
interruption splits a candidate event in two.

An overnight system should flag intervals with missing data
or motion that obscures the jaw signal. Such intervals provide
no evidence about whether the jaw was still. To assess candidate
events during sleep, compare the RF intervals with independently
scored reference events on a common time axis. Masticatory EMG
captures muscle activity, sleep channels identify sleep periods,
and audio--video recordings help interpret the accompanying
behavior \cite{miettinen2020scoring}. Each candidate event
record should include start and end times, the predicted
behavior, a prediction score, and signal-quality information.

\subsection{Nightly Activity Summaries}

The event record supports the summaries in
Fig.~\ref{fig:rf_information_flow}(f): the number of candidate
events, their cumulative duration, and their distribution over
time. Cumulative candidate-event duration is the sum of the
lengths of the final candidate intervals. When detections are
merged, this total includes any gaps bridged by the merging rule.
Nights with the same event count can have different cumulative
durations because candidate intervals can vary in length. Event
timestamps additionally show whether activity is clustered or
distributed across the night.

Let $T_{\mathrm{valid}}$ be the total usable recording time in
hours and $N$ the number of candidate events counted for those
intervals. Specify how events that cross a usable interval
boundary are counted. The observed candidate-event rate is
\begin{equation}
    R_{\mathrm{obs}} = \frac{N}{T_{\mathrm{valid}}}.
\end{equation}
For example, an 8-h recording containing 6~h of usable data and
60 candidate events gives 10 events per hour of usable recording.
Dividing the same 60 events by all 8~h yields 7.5 events/h and
implicitly counts the 2~h without usable observations as
event-free. Report the usable duration as the rate denominator
and the fraction of the recording that was usable as a measure
of coverage.

For a sleep-based RF rate, restrict both the event count and the
observation time to usable intervals identified as sleep. PSG
studies commonly calculate sleep-related activity indices from
sleep-time events and the corresponding sleep duration
\cite{miettinen2020scoring}. For RF--reference comparisons,
calculate both rates over the same usable sleep intervals.
Consistent event definitions and reported observation coverage
support comparisons of nightly summaries. Time-stamped event
records link each nightly count to the intervals that contributed
to it.

\section{Lessons from a 40-Participant Radar Study}

\subsection{Experimental Setup and Evaluation}

\begin{figure*}[!tp]
    \centering
    \includegraphics[width=0.95\textwidth]{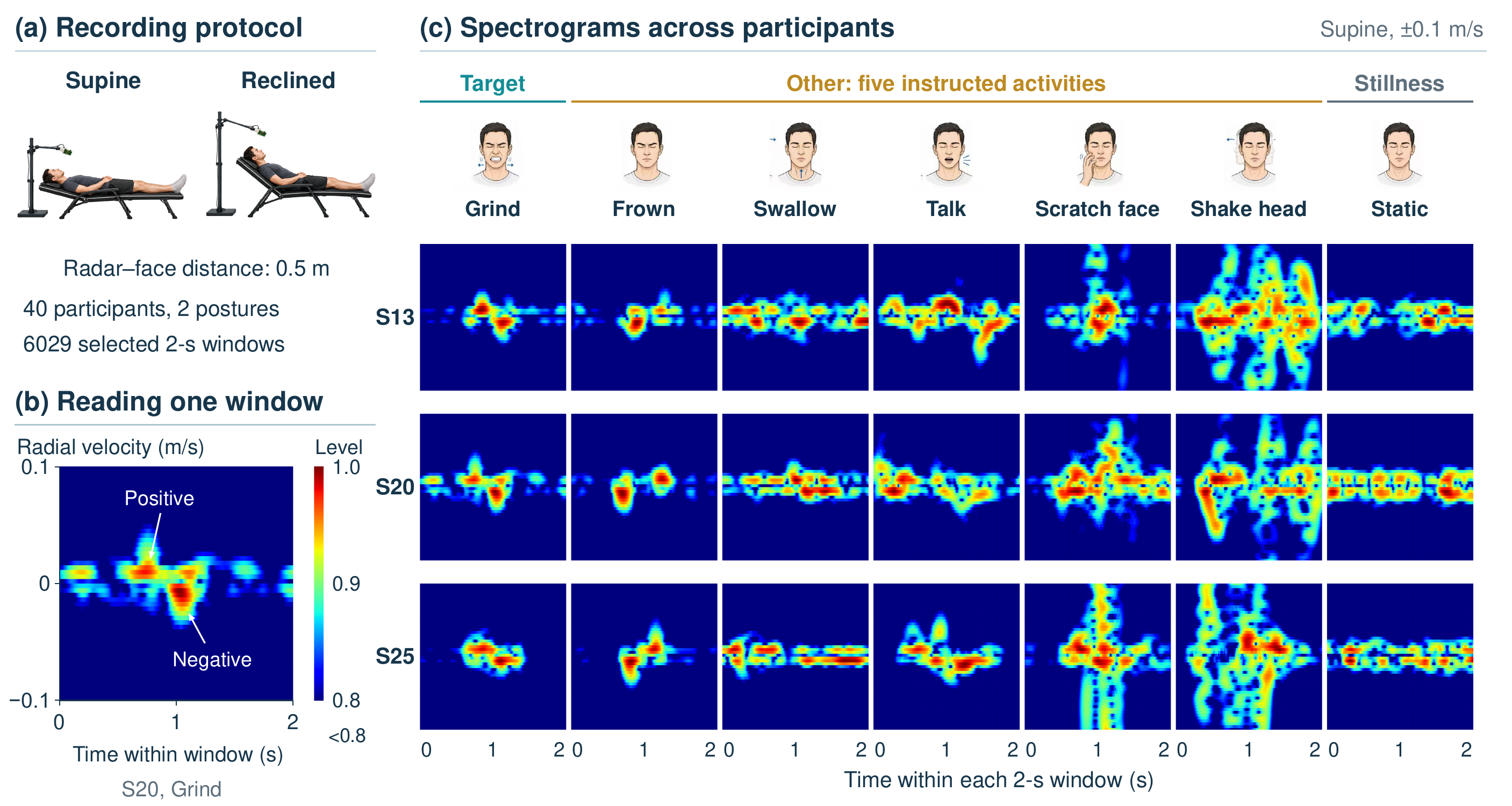}
    \caption{Radar case study.
    (a) Supine and reclined acquisition configurations.
    (b) One measured grinding window from S20.
    (c) Each row shows one supine participant (S13, S20, or S25). The
    columns show Grind, the five activities grouped under Other, and
    Static. In (b) and (c), each window spans 2~s and displays radial
    velocities from $-0.1$ to $+0.1$~m/s. Colors show signal levels
    scaled separately within each window.}
    \label{fig:radar_case_study}
\end{figure*}

We extended our earlier 20-participant investigation
\cite{guo2026teethgrinding} to 40 adults (21 men and 19 women)
to test whether classifiers trained on radar spectrograms could
distinguish instructed grinding from other movements and stillness
in windows from participants held out of training.
Participants performed the activities while awake, either
supine (lying flat) or reclined. A Texas Instruments
IWR6843AOPEVM radar was positioned approximately 0.5~m from
the face, as illustrated in
Fig.~\ref{fig:radar_case_study}(a).
All participants provided written informed consent before
data collection.

Following Section IV-A, we acquired data using one transmit
antenna and four receive channels, constructing spectrograms
from the first receive channel only. A 256-point range FFT
with a Hann window formed each distance profile. We searched
zero-based range bins 4--6 (approximately 0.4--0.6~m) near
the expected head distance. For example, a peak in bin 4 led
to a measurement from bin 3. We subtracted the full-recording
complex mean of the selected return. Both range selection and
mean subtraction used the full recording, so this implementation
was offline.

For the STFT (Section IV-B), we used an average slow-time
sampling rate of approximately 3200~chirps/s, a 1024-chirp
window (0.32~s), a 32-chirp hop (10~ms), and a 2048-point
FFT with zero-padding. Within each window, we subtracted the
complex mean and applied a Hamming window before the FFT.
The nominal frequency scale was 3.1~Hz (7.8~mm/s at 60~GHz),
and the frequency-grid spacing was about 1.6~Hz. We converted
the STFT magnitudes to dB and applied min--max normalization
separately to each selected 2-s crop before rendering.

Three labels defined the recognition task. For \emph{Grind},
participants brought their upper and lower teeth into contact,
slid the lower jaw backward, and returned it to its initial
position. \emph{Other} combined frowning, face scratching,
head shaking, swallowing, and simulated sleep talking.
For \emph{Static}, participants closed their eyes and remained
still. Each recording lasted approximately 40~s.
For Grind and Other, individual occurrences of the instructed
movements were located within the recording, and 2-s windows
were selected to capture those movements. Static windows were
selected from periods in which participants remained still.
Windows were manually screened using acquisition records and
spectrograms, with boundaries adjusted where needed.
We excluded failed recordings and windows with severe artifacts,
weak motion responses, or behavior inconsistent with the assigned
task, retaining 6,029 windows: 2,011 Grind, 2,018 Other, and
2,000 Static. The scores below therefore describe classification
on screened windows.

Evaluation used five subject-independent folds, each with
28 participants for training, four for validation, and eight
for testing. All windows from a participant remained
in the same partition within a fold, and each participant
appeared in the test set exactly once. Unlike a window-level
split, which could place windows from the same person in both
training and testing, this split tests recognition of instructed
movements in unseen participants. All models used the same
spectrogram inputs and participant partitions. For each class,
precision measures how often its predicted label was
correct, and recall measures how many of its true windows
were found. We took their harmonic mean (F1), averaged F1
equally across the three classes within each fold to obtain
Macro-F1, and report the mean and standard deviation over
the five test folds.

\subsection{What the Spectrograms Reveal}

Figure~\ref{fig:radar_case_study}(b) shows how the instructed
grinding movement appears in a spectrogram. Two localized
regions of spectral energy, or lobes, occur successively on
opposite sides of zero velocity. In this example, a
positive-velocity lobe is followed by a negative-velocity lobe.
This sequence indicates a reversal of motion along the radar's
line of sight, consistent with the instructed jaw slide and
return. Figure~\ref{fig:radar_case_study}(c) compares examples
from S13, S20, and S25 in the supine posture, using the same
time and velocity ranges. The Grind column shows a similar
paired structure across the three participants, although its
timing, width, and velocity extent vary. The pattern describes
both how fast reflecting surfaces move along the radar's line
of sight and how that movement develops over time.

Comparing the other columns shows why detecting movement
alone is insufficient for identifying grinding. Frowning also
produces compact lobes close to zero velocity, but in the displayed
examples, their order is reversed relative to grinding.
In the examples shown, swallowing produces a narrow band near zero
velocity, whereas simulated sleep talking produces several lobes over
the two-second window. Head shaking spans much more of the displayed
velocity range, and face scratching produces broader velocity excursions
concentrated around particular times. Velocity extent therefore
helps distinguish some larger movements, while the compact
orofacial patterns also differ in the timing and arrangement
of their components.

The Static column contains visible structure near zero velocity.
Each window was scaled independently, so weak background
fluctuations can become visually prominent even during
instructed stillness. A bright patch in a Static window can
represent a much weaker return than a patch of the same color
in a Grind window. Across windows, compare the timing, duration,
and velocity range of the visible features. Their similarities
across participants provide recognizable activity patterns,
while differences in their precise form make recognition on
unseen people an essential part of the evaluation.

\subsection{Recognition Results and Design Lessons}

Recognizing the activities in Fig.~\ref{fig:radar_case_study}
involves combining the local motion patterns within each window.
We compared four classifiers built on the same convolutional
neural network (CNN) front-end architecture, using different
approaches to combine the extracted features. The baseline
CNN averaged its features across both velocity and time,
yielding one feature vector for the window. The other models
averaged only across velocity, leaving an ordered sequence of
feature vectors, one per time position. These sequences were
processed by a bidirectional long short-term memory (BiLSTM)
network, a gated recurrent unit (GRU) network, or a Transformer
encoder with positional information. The recurrent and attention
modules allow features at different times to interact before
they are combined for classification.

Across the five test folds, mean Macro-F1 on the screened
windows was 78.09\% for the baseline and 88.32\%--89.26\%
for the sequence models, corresponding to gains of
10.23--11.17 percentage points
(Table~\ref{tab:radar_case_comparison}).
However, the sequence models also had more parameters.
A comparison at matched model size, with and without the original
time order, would help isolate the contribution of that order.

\begin{table}[!t]
    \centering
    \caption{Recognition performance and model size across
    five subject-independent test folds.}
    \label{tab:radar_case_comparison}
    \small
    \setlength{\tabcolsep}{5pt}
    \renewcommand{\arraystretch}{1.12}
    \begin{tabular}{lrr}
        \toprule
        \textbf{Model}
        & \textbf{Parameters}
        & \textbf{Macro-F1 (\%)} \\
        \midrule
        CNN
        & 93,859
        & $78.09 \pm 4.08$ \\
        CNN-BiLSTM
        & 358,435
        & $88.32 \pm 2.00$ \\
        CNN-GRU
        & 192,931
        & $89.02 \pm 1.73$ \\
        CNN-Transformer
        & 375,203
        & $89.26 \pm 2.29$ \\
        \bottomrule
    \end{tabular}
\end{table}

The differences among the sequence-processing models were much
smaller than their differences from the baseline.
CNN-Transformer achieved the highest mean Macro-F1 (89.26\%),
only 0.24 percentage points above CNN-GRU (89.02\%), which
used 192,931 trainable parameters, about half the 375,203
used by CNN-Transformer. CNN-BiLSTM also used substantially
more parameters than CNN-GRU without achieving a higher mean
score. These results make CNN-GRU a compact candidate when
model storage is constrained and show why recognition performance
and model size should be considered together.

The case study follows a measurable motion pattern through its
representation, classification, and evaluation on unseen people.
The classifier assigned one of three labels to a selected
two-second window. An overnight system must also detect
candidate events in continuous recordings and establish which
coincide with independently scored jaw-muscle activity during
sleep.

\section{Toward Overnight and Multi-Night Monitoring}

Continuous RF observation during sleep already has practical
precedents. Zhao \textit{et al.} investigated sleep staging from
radio signals with synchronized sleep references
\cite{zhao2017rfsleep}, while Yang \textit{et al.} used nocturnal
breathing, including contactless measurements at home, to assess
Parkinson's disease \cite{yang2022parkinson}. These studies
connect wireless measurements with physiological interpretation
over extended recordings. For SB monitoring, the goal is to
record when candidate jaw movements occur, how long they last,
and how much usable sleep time the sensor observes on each night.

\subsection{Evidence Levels and Validation}

Table~\ref{tab:overnight_evidence} organizes the evidence required
for overnight RF monitoring into five levels, from physical motion
observability (L0) to multi-night validation (L4). Our case study
addresses L1 by classifying preselected windows from 40 awake
participants. At L2, the system must locate candidate events in
continuous, unscreened recordings containing quiet periods and
competing movements, without predefined event boundaries.

At L3, reference scorers identify episodes of jaw-muscle
activity and determine sleep status independently of the RF
predictions. Matching their scores to time-aligned RF detections
tests which candidate events correspond to jaw-muscle activity
during sleep. Repeating it across nights at home
tests whether that correspondence persists as posture, device
placement, and activity change. For each night, compare RF and
reference event rates over the same usable sleep intervals and
report the fraction of the recording with usable RF data. A
change in event count is difficult to interpret when coverage
also changes. L3 evaluates individual events, while L4 evaluates
the nightly measurements derived from them.

\begin{table}[!t]
    \centering
    \caption{Evidence levels for overnight RF monitoring.}
    \label{tab:overnight_evidence}
    \footnotesize
    \setlength{\tabcolsep}{3pt}
    \begin{tabularx}{\columnwidth}{@{}l
        >{\raggedright\arraybackslash}p{0.32\columnwidth}
        >{\raggedright\arraybackslash}X
        >{\raggedright\arraybackslash}p{0.21\columnwidth}@{}}
        \toprule
        \textbf{Level} & \textbf{Evaluation question}
            & \textbf{Evidence needed} & \textbf{Status} \\
        \midrule
        L0 & Can RF observe jaw-related motion?
           & Phase--motion relationships and measured responses
           & Section III. \\
        \addlinespace[2pt]
        L1 & Can instructed activities be classified in preselected
             windows?
           & Labelled awake windows and a stated training/test split
           & Earlier studies: 3 and 20 participants; present case: 40. \\
        \addlinespace[2pt]
        L2 & Can the system find candidate events in continuous
             recordings?
           & Unscreened recordings with competing movements, event
             metrics, and coverage
           & Proposed validation. \\
        \addlinespace[2pt]
        L3 & Do RF candidate events match independently scored
             jaw-muscle events during sleep?
           & Synchronized RF and PSG with independent reference
             scoring
           & Proposed validation. \\
        \addlinespace[2pt]
        L4 & Do nightly RF estimates agree with the reference across
             nights at home?
           & Paired nightly RF and reference estimates across nights
             at home, with reported coverage
           & Proposed validation. \\
        \bottomrule
    \end{tabularx}
\end{table}

\subsection{Technical Directions for Home Monitoring}

When the radar marks a possible jaw movement, can a simultaneous
change in heart rate or breathing help distinguish that movement
from another facial action? This is the question that an additional
chest measurement should answer. Contactless breathing and heart-rate
measurements have already been demonstrated
\cite{adib2015vitalradio}. Mizumori \textit{et al.} recruited 14
participants. Heart rate rose above 110\% of the second-night
mean before 299 of 324 EMG-defined SB events (92.3\%), while
1,239 such rises occurred in total \cite{mizumori2013prediction}.
A rise can therefore provide a timing cue, but on its own it gives
limited evidence that a particular movement was SB. To test whether
these cues add information, compare a model using head-region
motion alone with one that also uses cardiac and respiratory signals
from the chest. Evaluate both on the same recordings against the
same reference events, and report event sensitivity and false
detections per usable hour. For sustained clenching, use jaw EMG
with the sleep and behavioral reference channels to identify the
contraction. Then ask whether the radar captures its onset, its
release or motion during the intervening hold.

Obtaining these cues consistently depends on maintaining
observation of the relevant body regions. Range-and-angle
tracking can update the head region as the sleeper changes
position, while an additional radar or Wi-Fi link offers a
complementary view of jaw motion. In a shared bed, spatial
tracking also provides a basis for associating movement and
cardiopulmonary measurements with the intended sleeper.
Report event sensitivity, false detections per usable hour, and
the fraction of usable recording time separately by sleeper
orientation, device placement, and bed occupancy (one or two
people).

These variations also need to be represented in the data used
to develop the system. Reference-synchronized recordings anchor
the event labels, while grinding sounds can provide provisional
labels for audible grinding. A quiet recording can still contain
jaw-muscle activity, so intervals without grinding sounds should
not automatically be labelled event-free. A model can first learn
recurring signal patterns from unlabelled nights. Its ability to
identify sleep-related jaw activity must then be tested against
independently scored events in participants held out from model
development. Shared datasets should retain activity timing,
sensing geometry, quality flags, and participant and night
identifiers, allowing researchers to reproduce evaluations
across people and recording conditions.

A final question is whether the bedside device can keep recording
usable data from bedtime to morning. Local processing can retain raw
bedroom signals on the device while producing event summaries,
timestamps, and quality records. Run the model for a full night on
the intended device and report any gaps in its output alongside
processing time, memory use and power consumption. Retaining event
times and signal-quality flags would let a reviewer check whether
an unexpectedly low nightly count coincided with a loss of usable
recording time.

\section{Conclusion}

A bedside radar can register small movements of the jaw and
overlying skin, but interpreting them as SB requires validation
against independently scored jaw-muscle activity during sleep.
In our study of 40 awake adults, models retaining temporal
information outperformed a model that averaged features across
each window when classifying preselected grinding, other-activity,
and stillness windows from unseen participants. These findings
support contactless motion recognition rather than establish
natural-sleep SB monitoring. Further validation must link RF
detections to reference-scored events in continuous sleep
recordings and assess their reliability across postures,
recording conditions, and nights at home. Such validation is
essential for distinguishing genuine changes in nightly jaw
activity from changes in what the sensor can reliably observe.

\FloatBarrier

\bibliographystyle{IEEEtran}
\bibliography{bibtex/references}

\end{document}